\documentclass[aps,pra,reprint,superscriptaddress,nofootinbib,longbibliography,floatfix]{revtex4-2}

\usepackage[T1]{fontenc}
\usepackage{lmodern}
\usepackage{amsmath,amssymb,amsthm,mathtools,bm}

\usepackage{booktabs}

\usepackage{xcolor}
\usepackage{microtype}
\usepackage{graphicx}
\usepackage[colorlinks=true,allcolors=blue!55!black]{hyperref}

\hypersetup{pdftitle={GHZ-based quantum contract signing with conditional activation},
  pdfauthor={Anonymous Authors}}
\allowdisplaybreaks[2]
\AtBeginDocument{%
  \lefthyphenmin=3\relax
  \righthyphenmin=3\relax
  \hyphenpenalty=220\relax
  \doublehyphendemerits=16000\relax
  \finalhyphendemerits=9000\relax
}

\newtheorem{lemma}{Lemma}
\newtheorem{theorem}{Theorem}
\newtheorem{proposition}{Proposition}
\newcommand{\bits}{\{0,1\}}
\newcommand{\xor}{\mathbin{\oplus}}

\begin{document}
\title{GHZ-based quantum contract signing with conditional activation}
\author{Qin Liu}
\affiliation{National Laboratory of Solid State Microstructure, School of Physics, and Collaborative Innovation Center of Advanced Microstructures, Nanjing University, Nanjing 210093, China}
\author{Kaichen Zhong}
\affiliation{National Laboratory of Solid State Microstructure, School of Physics, and Collaborative Innovation Center of Advanced Microstructures, Nanjing University, Nanjing 210093, China}
\affiliation{Kuang Yaming Honors School, Nanjing University, Nanjing 210023, China}
\author{Ziqing Liu}
\affiliation{National Laboratory of Solid State Microstructure, School of Physics, and Collaborative Innovation Center of Advanced Microstructures, Nanjing University, Nanjing 210093, China}
\author{Ge Yang}
\affiliation{MatricTime Quantum Technology Co. Ltd., Nanjing 211899, China}
\author{Shengjun Wu}
\affiliation{National Laboratory of Solid State Microstructure, School of Physics, and Collaborative Innovation Center of Advanced Microstructures, Nanjing University, Nanjing 210093, China}
\author{Zeng-Bing Chen}
\affiliation{National Laboratory of Solid State Microstructure, School of Physics, and Collaborative Innovation Center of Advanced Microstructures, Nanjing University, Nanjing 210093, China}
\affiliation{MatricTime Quantum Technology Co. Ltd., Nanjing 211899, China}
\date{December 30, 2026}

\begin{abstract}
Contracts with delayed activation require evidence that both signers
can verify without disclosing the contract to the activating party.
We propose a three-party quantum contract-signing protocol based
on GHZ states. All quantum measurements precede activation.
Once the activating party releases its classical records, each signer
verifies the contract independently. Under explicit commitment and
communication assumptions,
we establish contract binding, privacy from the activating party,
and agreement after a valid release when at most one participant
is dishonest. Parity checks and classical error correction allow
the signers to recover the agreed digest in the presence of noise.
With ideal calibrated measurements and truthful reporting, a GHZ
state mixed with $4\%$ white noise gives an error probability of
$2\%$ for each of the three working parities. For any biseparable
three-qubit state, the largest of these probabilities is at least
$1/6$. Including the parity between the two signers in the maximum
raises this tight lower bound to $1/5$ using the same test outcomes.
\end{abstract}
\maketitle

\section{Introduction}
\label{sec:intro}

Contract signing is a mutual exchange of evidence that two parties
have agreed to the same terms. Each signer must be able to verify
the other's assent to a particular document. A central difficulty
arises when messages are exchanged sequentially. One signer
may obtain sufficient evidence to enforce the agreement while the
other is still waiting for the final message.

Classical protocols address this asymmetry in several ways. Gradual
exchange limits the advantage either signer can gain by stopping
early~\cite{Even1985ContractSigning,BenOr1990}. Optimistic protocols
invoke a trusted third party when the ordinary exchange
fails~\cite{Asokan2000}. Franklin and Reiter allowed the intermediary
to deviate independently while excluding collusion with a
signer~\cite{Franklin1997SemiTrusted}. Concurrent signatures
separate the exchange of signatures from their attribution. Releasing
a value called the \emph{keystone} makes both signatures attributable
to their authors~\cite{Chen2004}. These approaches illustrate how
the allocation of trust depends on who controls the last message
and what that message reveals.

Quantum information offers an additional way to generate evidence.
Local measurements of a shared state produce records whose correlations
can reveal the entanglement of the source.
A contract may, however, take effect weeks or months after its terms
are fixed. If verification requires a later quantum measurement,
coherence must survive that delay. An alternative is to measure
during signing and retain the resulting correlations in classical
records. The physical question is then which features of those records
require entanglement under the prescribed measurements.

Previous proposals address both timing and storage.
Bouda \emph{et al.} use decoherence in tamper-proof devices
to synchronize an exchange~\cite{Bouda2008}. In the optimistic
protocol of Paunkovi\'c, Bouda, and Mateus, a signer can ask
a judge to bind the contract after an interruption and may
then need to measure the remaining
qubits~\cite{Paunkovic2011Fair,Bozin2024}. Cai, Wang, and Wang
reduce communication by omitting signatures on intermediate
messages~\cite{Cai2019}. A later single-particle protocol removes
the need for long-term quantum storage~\cite{Cai2022Practical}.
Quantum digital signatures also allow recipients to measure
states on receipt and keep classical records for later
verification~\cite{Dunjko2014,Collins2014}. In a contract,
each signer must in turn be able to verify the other's assent.

The choice of evidence determines what the intermediary learns.
In the entangled-pair protocol
of Yadav \emph{et al.}, a signer seeking a binding decision gives the
judge a contract hash~\cite{Yadav2019QCS}. In the single-photon
scheme of T.~Cao \emph{et al.}, the trusted party compares two
signed copies~\cite{Cao2020}. In a three-party e-commerce
experiment by X.-Y.~Cao \emph{et al.}, the client forwards the
contract to the intermediary and both verify the merchant's
signature~\cite{Cao2024}. Other work explores how to coordinate
delivery by simultaneous dense coding~\cite{Situ2015SimultaneousDenseCoding}
and how to extend signing to multiple clients~\cite{Liu2023Multiparty}.
A precedent for using Greenberger--Horne--Zeilinger (GHZ) states
comes from de Sousa and Ramos~\cite{deSousa2006Contract}. Their
intermediary relays the exclusive OR of two RSA signatures so that
each signer can recover the other's signature.

We consider a setting in which the parties want to agree on a document
now and verify it once a specified condition holds. Can an intermediary
enable both signers to do so while the document remains private?
In our protocol, Alice and Bob agree on a digest and encode the same
error-correcting codeword into two sets of GHZ correlations. They
privately check each other's records before declaring readiness.
Once both are ready and the condition holds, Charlie sends them the
same classical information. Alice and Bob then verify their records
independently. Charlie receives neither the contract nor the private
records and has no role in deciding the outcome.

This separation of measurement and activation lets us ask what the
quantum states contribute to the reliability of the evidence. Two
local measurement settings suffice to witness GHZ
entanglement~\cite{Toth2005TwoSettings,Toth2005Formalism}, and
stabilizer expectations constrain the fidelity of the measured
state~\cite{Kalev2019}. Whereas dedicated GHZ verification protocols
can optimize their measurement choices~\cite{Li2020}, here the
signing procedure fixes the measurements. We derive tight limits on
the parity errors of biseparable states and show how the same
$Z$-basis data strengthen these limits. A separate Mermin
test~\cite{Greenberger1990Bell,Mermin1990Extreme} probes nonlocality
under isolated inputs. We distinguish these physical statements
from the signing guarantees that follow from commitments, consistent
messaging, and the release rule.

Sections~\ref{sec:model} and~\ref{sec:protocol} describe the model
and protocol. Section~\ref{sec:guarantees} proves the signing
guarantees. Section~\ref{sec:finite} connects the finite samples
to working errors and GHZ fidelity. Section~\ref{sec:performance}
quantifies noise tolerance and the advantage of tripartite
entanglement. Section~\ref{sec:conclusion} gives our conclusions.

\section{Contract model and quantum records}
\label{sec:model}

\subsection{Participants and communication}

Alice ($A$) and Bob ($B$) are the signers. They know the contract
and agree with Charlie ($C$) on an activation condition that all
three can check. Charlie holds the information needed to complete
verification. He releases it only after both signers have declared
readiness and the agreed condition holds. If the signers' private
checks reveal inconsistent records, they abort before activation.
After a valid release, each signer makes a local decision.
All three parties may finish their quantum measurements before the
waiting period begins.

Classical messages are authenticated. A party sending a \emph{shared}
message sends the same content to the other two and retains a copy.
A \emph{private} message travels over a confidential channel between
Alice and Bob. Neither signer sends the contract or its digest to
Charlie. A commitment lets its sender fix a value while keeping
it hidden. To open it, the sender supplies the value and the
randomness needed to verify it against the original commitment.
The recipients of a commitment and of its opening need not be the same.

For each session, let $T$ denote the ordered sequence of shared
messages, including their senders and unique message identifiers.
Each participant keeps a local record of the messages sent and
received. We assume that the records of honest participants are
consistent prefixes of the same immutable sequence, even when
delivery times differ. Agreement on content and order is an additional assumption
beyond sender authentication~\cite{Defago2004}.
We bound the probability of a failure of attribution, ordering, or
consistency by $\varepsilon_T$. Withholding a required message can
prevent completion.

We consider one session at security parameter $\lambda$. A quantum
polynomial-time adversary can control at most one of the three
participants, chosen before the session. Its polynomial-size quantum
auxiliary state satisfies the setup assumptions of the primitives
and is independent of later challenge bits. Section~\ref{sec:guarantees}
states the corresponding binding and hiding assumptions. The
physical estimates in Secs.~\ref{sec:finite} and~\ref{sec:performance}
specify separately which operations and reports must be trusted.

\subsection{From the contract to a codeword}

Let $\mathcal M$ be the byte string representing the contract under
the signers' agreed normalization rule. Let $\eta$ denote the unique
session identifier, and let $\theta$ encode the agreed conditions.
With $A,B,C$ denoting the parties' identifiers and $\Vert$ denoting
unambiguous concatenation of the encoded fields, each signer uses
the collision-resistant hash $H$ to compute a $k$-bit digest
\begin{equation}
h=H(\eta\Vert A\Vert B\Vert C\Vert\theta\Vert\mathcal M).
\label{eq:digest}
\end{equation}
This ties the document to the session, the participants, and the
activation conditions.

To recover the digest from noisy measurements, Alice and Bob use
a binary $[n,k,d]$ code of minimum distance $d$. Its encoder
$\mathcal E$ maps $h$ to a codeword $c=\mathcal E(h)$ of length
$n$. The decoder $\mathcal D$ returns the digest associated with
the unique codeword within Hamming distance
$t=\lfloor(d-1)/2\rfloor$, or $\bot$ if no such word exists.
Both operations are local. Neither signer sends Charlie the
codeword or a contract-dependent syndrome.

\subsection{From GHZ correlations to parity errors}

The ideal resource is the three-qubit state
$|\mathrm{GHZ}\rangle=(|000\rangle+|111\rangle)/\sqrt2$, with
one qubit at each site. Measuring all qubits in the $X$ basis
gives an even parity, while measuring them in the $Z$ basis gives
three identical bits. These relations follow from the stabilizers
$X_AX_BX_C$, $Z_AZ_C$, and $Z_BZ_C$. They let the signers
read a bit from correlations even though an individual ideal
outcome is random.

On a copy used for parameter estimation or signing, participant
$K\in\{A,B,C\}$ applies the Pauli operation $X^{a_K}Z^{u_K}$
with $a_K,u_K\in\bits$. A measurement outcome is written as a bit
$x_K$ or $z_K$, with $0$ and $1$ corresponding to eigenvalues
$+1$ and $-1$. The operator $Z$ reverses the sign of an $X$
outcome, and $X$ reverses the sign of a $Z$ outcome. Removing these
known signs gives the residuals
\begin{equation}
\begin{aligned}
\Delta_X&=\bigoplus_{K\in\{A,B,C\}}(x_K\xor u_K),\\
\Delta_{KL}&=z_K\xor z_L\xor a_K\xor a_L.
\end{aligned}
\label{eq:residuals}
\end{equation}
Here $\xor$ is addition modulo two, and $KL$ ranges over
$AB,AC,BC$. A residual of one is a parity error. All residuals
vanish for ideal GHZ copies. On every $Z$ record,
$\Delta_{AB}=\Delta_{AC}\xor\Delta_{BC}$.

Test copies estimate the frequency of each residual. Working copies
carry the code bits, and their residuals determine how closely the
reconstructed words match $c$. A separate set of copies tests
nonlocality before the signers encode any bits.

\section{Quantum contract-signing protocol}
\label{sec:protocol}

The parties first fix the session parameters, the hash and code,
the commitment scheme, and the loss rule. They choose a Mermin
threshold $M_{\min}>2\sqrt2$, parameter-estimation (PE) limits
$\tau_\ell$ for $\ell\in\{X,AB,AC,BC\}$, and an integer error
cutoff $t_s\le t$ for each working stream $s$. Commitments are
identified by session, sender, stage, copy, role, and field as
applicable. Table~\ref{tab:messages} follows a session from the
first exchange of commitments to local verification.

\begin{table*}[t]
\caption{Messages exchanged in a session. $K$ denotes each of $A,B,C$.
Alice and Bob use their private channel for the openings in P1 and P6.
Charlie releases only his own working records in P7.}
\label{tab:messages}
\begin{ruledtabular}
\begin{tabular*}{\textwidth}{@{\extracolsep{\fill}}lll}
Stage & Sender $\to$ recipient & Information transmitted\\
\hline
P1\quad Agreement & $A\to B,C$ and $B\to A,C$ & Digest commitments $D_A^0,D_B^0$ and their identifiers\\
& $A\leftrightarrow B$ privately & Digest values and opening randomness\\
P2\quad Distribution & Source $\to A,B,C$ & One qubit of each numbered triple per party\\
P3\quad Certification & Interface $\to$ each device & Its local setting, with the joint setting withheld until outputs are fixed\\
& $K\to$ other two & Outcome commitments, then openings checked against sealed data\\
P4\quad Estimation & $K\to$ other two & Label commitments, then outcome commitments, then both openings\\
P5\quad Encoding & $K\to$ other two & Label commitments followed by outcome commitments, no openings\\
P6\quad Readiness & $A\leftrightarrow B$ privately & Working labels, masks, outcomes, and opening randomness\\
& $A\to B,C$ and $B\to A,C$ & Each signer's readiness message after successful private checks\\
P7\quad Activation & $C\to A,B$ & The same complete opening of Charlie's working records\\
P8\quad Verification & No transmission & Alice and Bob independently check their local evidence\\
\end{tabular*}
\end{ruledtabular}
\end{table*}

\subsection{Agreement and resource tests}

\textbf{P1. Agree on the contract.}
Alice and Bob separately evaluate Eq.~\eqref{eq:digest} on their
copies of the contract, obtaining $h_A^0$ and $h_B^0$. Alice sends
her commitment $D_A^0$ to Bob and Charlie. Bob sends $D_B^0$ to
Alice and Charlie. The superscript $0$ identifies the original
digest records for this session.

Alice sends Bob her digest and the randomness needed to open
$D_A^0$ over their private channel. Bob sends Alice the corresponding
opening of $D_B^0$. Each checks the opening against the original
identifier and compares the digests. A failed opening or a mismatch
ends the session. Otherwise both retain the original records and
compute $c=\mathcal E(h)$ for the common digest $h$. Charlie sees
the commitments and identifiers but receives none of the private
openings.

\textbf{P2. Distribute and assign the triples.}
The source sends each party one qubit of every numbered triple.
Once the receipt records are fixed, the parties use a common
random seed to select $N_M$ triples for certification. They pair
the rest at random and allocate the pairs uniformly to $m$ PE
positions and $n$ working positions for each signer. Of the
$N=N_M+2m+4n$ assigned triples, only the $4n$ working triples
carry code bits. Replacement of a working copy is allowed only
before label commitment.

\textbf{P3. Test nonlocality.}
A trusted classical interface, part of the test apparatus, selects $XXX$, $XYY$, $YXY$, or
$YYX$ uniformly in each trial. It sends each isolated station
only its own setting and seals all three responses before the
joint setting is disclosed or communication resumes. A missing
response receives the prescribed outcome. Each party sends an
outcome commitment to both others. Once all commitments are in
place, the parties open them to one another and check the values
against the sealed data. They count every scheduled trial and stop
if the lower confidence bound $M_L$ in Eq.~\eqref{eq:ML} falls
below $M_{\min}$.

\textbf{P4. Estimate parity errors.}
The Mermin test probes nonlocality. To estimate errors in the
bases used for signing, each party independently draws uniform
Pauli labels for the PE copies, applies the corresponding operations,
and sends commitments to the labels to both others. After the
labels are fixed, an independent fair coin for each pair assigns
one triple to $XXX$ and the other to $ZZZ$. Each party measures
its qubits and sends the other two commitments to the outcomes.
Once all outcome commitments are fixed, the three parties open
the PE labels and outcomes to one another.

Each party now uses Eq.~\eqref{eq:residuals} to compute
$\widehat e_\ell$, the frequency of residual one among the $m$
copies measured in the relevant basis. One $Z$ record supplies
all three pairwise comparisons. The parties stop if any upper
estimate $e_\ell^U$ in Eq.~\eqref{eq:serfling-bound} exceeds
$\tau_\ell$. We denote passage of all four tests by $A_{\mathrm{PE}}$.

\subsection{Encoding the same bit in two directions}

\textbf{P5. Encode and measure the working pairs.}
For each position $j$, Alice encodes $c_j$ on one pair of triples
and Bob encodes the same bit on a second pair. Write $G=A$ or
$G=B$ for the signer who encodes the bit on the pair in question.
On each copy, every participant $K$ draws fresh independent uniform
masks $\mu_K^X,\mu_K^Z$. Only $G$ adds $c_j$ modulo two to
both masks to obtain the Pauli labels. Equivalently, the masks
and labels obey
\begin{equation}
\begin{aligned}
\mu_K^X&=
\begin{cases}
u_K\xor c_j, & K=G,\\
u_K, & K\ne G,
\end{cases}\\[2pt]
\mu_K^Z&=
\begin{cases}
a_K\xor c_j, & K=G,\\
a_K, & K\ne G.
\end{cases}
\end{aligned}
\label{eq:imprint}
\end{equation}
The superscript identifies the measurement basis whose outcome
the mask affects. We suppress the position, pair, and copy indices
on local variables. Charlie always uses his masks unchanged.

Each party applies $X^{a_K}Z^{u_K}$ and sends the other two
commitments to $a_K,u_K$. Only after all labels have been committed
does a fresh fair coin assign one copy of each pair to $XXX$ and
the other to $ZZZ$. Each party measures its qubits and immediately
sends commitments to its outcomes to both others. The values stay private. The remaining steps are classical.

To see how the bit enters the correlations, write
$U=\bigotimes_{K=A,B,C}X^{a_K}Z^{u_K}$,
$b=u_A\xor u_B\xor u_C$, and $\bar a_K=1\xor a_K$.
For an ideal triple,
\begin{equation}
U|\mathrm{GHZ}\rangle=
\frac{|a_Aa_Ba_C\rangle+(-1)^b
|\bar a_A\bar a_B\bar a_C\rangle}{\sqrt2}.
\label{eq:encoded-ghz}
\end{equation}
The relative sign fixes the $X$ parity, while the two basis
strings fix the pairwise $Z$ parities. For example, take $G=A$,
$c_j=1$, and a draw in which all masks on this pair are zero.
Both triples become $(|100\rangle-|011\rangle)/\sqrt2$.
The three $X$ outcomes on one copy have odd parity. On the
other copy, Alice's and Charlie's $Z$ outcomes differ.

\begingroup
\interlinepenalty=10000
After a valid release, each signer removes the masks to obtain
two estimates of $c_j$ from the pair encoded by $G$,
\begin{equation}
\begin{aligned}
\widetilde c_{X,j}^{(G)}
 &=\bigoplus_{K\in\{A,B,C\}}(x_K\xor\mu_K^X),\\
\widetilde c_{Z,j}^{(G)}
 &=z_G\xor z_C\xor\mu_G^Z\xor\mu_C^Z.
\end{aligned}
\label{eq:words}
\end{equation}
\par\endgroup
\noindent We label each stream by its encoding signer and basis,
$s\in\mathcal S=\{AX,AZ,BX,BZ\}$. For example,
$\widetilde c_{AZ}$ collects the $n$ bits $\widetilde c_{Z,j}^{(A)}$.
Let $\mathbf e_s$ collect the residuals on the corresponding
copies. The $AX$ and $BX$ streams use $\Delta_X$, while $AZ$
and $BZ$ use $\Delta_{AC}$ and $\Delta_{BC}$, respectively.
All four words equal $c$ in the ideal case.

\subsection{Private checks and conditional activation}
\label{sec:acceptance}

\textbf{P6. Check the signers' records.}
After all three participants have committed their outcomes,
Alice and Bob privately exchange their working labels, masks,
outcomes, and opening randomness. Each verifies both original
digest commitments and their openings, checks digest agreement,
and matches every working opening to the corresponding commitment.
Each checks the other signer's masks using Eq.~\eqref{eq:imprint}
and the agreed word $c$. An inconsistency ends the session.
Otherwise Alice sends a readiness message (READY) to Bob and
Charlie, and Bob sends READY to Alice and Charlie. Charlie receives no
private record from either signer.

\textbf{P7. Release the activation information.}
Charlie waits for both readiness messages and the agreed condition.
He then sends Alice and Bob the same complete opening of his working
records, including the labels, masks, outcomes, and opening randomness.
A message addressed to only one signer does not constitute a valid
release. A signer awaiting required data cannot yet accept.

Each signer uses the prefix of $T$ ending with Charlie's
first complete valid release. With $\mathcal O_{AB}$ denoting
the private records retained from P1 and P6, the evidence held
by signer $K\in\{A,B\}$ is
\begin{equation}
E_K=(T,\mathcal O_{AB}).
\label{eq:evidence-package}
\end{equation}
Charlie's opening is already part of $T$. Each signer waits
for all earlier shared messages before proceeding to P8.
The private records $\mathcal O_{AB}$ remain with Alice and Bob.

\subsection{Independent local verification}
\label{sec:verification}

\textbf{P8. Verify the contract.}
Each signer first checks the session identifier and the completeness,
origin, order, and uniqueness of the required records. The signer
recomputes $h_{\mathcal M}$ from the contract by Eq.~\eqref{eq:digest}
and verifies the two original P1 openings, requiring
\begin{equation}
h_{\mathcal M}=h_A^0=h_B^0.
\label{eq:p1-check}
\end{equation}
The signer recomputes the codeword and verifies the commitments,
openings, and label--mask relations of all three participants.
The signer also checks the partition and basis assignments, matches
the Mermin outcomes to the sealed data, and recomputes the P3
and P4 tests. Both readiness messages, the activation condition,
and Charlie's complete release to both signers must be valid.

Each signer next recomputes the four residual vectors from the
opened records. With $w(\mathbf e_s)$ denoting the Hamming weight,
the raw records must satisfy
\begin{equation}
w(\mathbf e_s)\le t_s\le t
\qquad\text{for every }s\in\mathcal S.
\label{eq:raw-region}
\end{equation}
A failed check ends verification before decoding. If all checks
pass, the signer reconstructs the four words using Eq.~\eqref{eq:words}
and decodes each one. The signer accepts and retains the evidence
only if all four decoders return $h_{\mathcal M}$. A decoding
failure or a different digest leads to rejection. Neither signer
sends the evidence to Charlie.

\section{Correctness and signing guarantees}
\label{sec:guarantees}

At P8 each signer compares the digest fixed in P1 with four
noisy words reconstructed from measurements. We first establish
what these words must decode to, then compare the records that
can arise in one session.

\subsection{Recovery of the agreed digest}

\begin{lemma}[Recovery after the raw checks]
\label{lem:decode}
If the checks preceding decoding in P8 pass, each reconstructed
word decodes to the digest $h_{\mathcal M}$ fixed by the original
openings.
\end{lemma}

\begin{proof}
On an $X$ copy, replacing each mask in Eq.~\eqref{eq:words}
by its expression in Eq.~\eqref{eq:imprint} adds $c_j$ exactly
once, through $G$. The remaining terms give $\Delta_X$.
On a $Z$ copy, only the mask of $G$ contains $c_j$, and the
remaining terms give $\Delta_{GC}$. Thus for each stream
\begin{equation}
\widetilde c_s=\mathcal E(h_{\mathcal M})\xor\mathbf e_s,
\qquad s\in\mathcal S.
\label{eq:word-recovery}
\end{equation}
The equality holds for any opened values that meet the checked
relations, since the signer computes the word and the residuals
from those same values. By Eq.~\eqref{eq:raw-region}, the word is
within distance $t$ of $\mathcal E(h_{\mathcal M})$. The minimum
distance $d\ge2t+1$ makes the radius-$t$ balls around distinct
codewords disjoint. Hence
$\mathcal D(\widetilde c_s)=h_{\mathcal M}$ for every $s$.
\end{proof}

The raw checks determine which errors the signers tolerate.
Decoding recovers the agreed digest within this region and cannot
rescue a record that failed an earlier check. With ideal GHZ copies,
honest measurements yield zero residuals. For noisy copies, a
session may fail at certification, parameter estimation, or raw
verification. Section~\ref{sec:performance} quantifies this
probability for honest operation.

\subsection{Binding, privacy, and agreement}

We use three session-wide error bounds for the classical primitives.
The probability of producing a collision in $H$ is bounded by
$\varepsilon_H$. The commitment binding error $\varepsilon_{\mathrm b}$
bounds the probability of producing two valid openings of the same
identified commitment to different field values. It permits multiple
openings to the same value. We use this computational notion with
quantum auxiliary input~\cite{AmbainisRosmanisUnruh2014}.
The hiding error $\varepsilon_{\mathrm p}$ bounds the distinguishing
advantage for the joint vector of unopened honest commitments,
including the receiver's allowed interaction and auxiliary state.
These bounds cover all instances used in one session.

\emph{Contract binding.}
Fix the original session data and P1 identifiers. Let
$\Omega_{\mathrm s}$ be the event that a participant produces
two distinct normalized contract strings with complete records
that both pass P8 for this session. One of the two records may
be the evidence retained by an honest signer. The experiment uses
actual openings supplied with the records.

\emph{Privacy from Charlie.}
When Charlie is the potentially dishonest participant, both
signers are honest. Compare two contracts with the same visible
metadata, activation rule, and external history of inputs to that
rule. Charlie starts with the same strategy and auxiliary state
in the two experiments. His view comprises all messages and
quantum systems available to him throughout the session, including
any observable readiness and acceptance or abort information.
Let $\beta_C$ be the absolute difference between the probabilities
that a distinguisher outputs one in the two experiments.

\emph{Agreement after a valid release.}
Once every honest signer has received the shared record through
Charlie's first complete valid release, compare the local
P8 decisions for the same candidate contract. Let
$\Omega_{\mathrm a}$ be the event that this point is reached and
a complete set of records produced for the session passes P8,
yet an honest signer's retained evidence fails P8 for that
contract. This includes a discrepancy between two honest signers.
The comparison is part of the analysis and requires no additional
message. The event probability is measured over all executions,
including those in which release never occurs.

\begin{theorem}[Signing guarantees]
\label{thm:security}
In the single-session model of Sec.~\ref{sec:model}, suppose that
at most one participant is dishonest. Honest participants use
fresh independent masks on each working copy. Each honest signer
sends READY only after all P6 checks pass. Under the commitment and
communication assumptions above,
\begin{equation}
\begin{aligned}
\Pr[\Omega_{\mathrm s}]&\le
   \varepsilon_H+\varepsilon_{\mathrm b}+\varepsilon_T,\\
\beta_C&\le\varepsilon_{\mathrm p},\\
\Pr[\Omega_{\mathrm a}]&\le
   \varepsilon_{\mathrm b}+\varepsilon_T.
\end{aligned}
\label{eq:security-bounds}
\end{equation}
\end{theorem}

\begin{proof}
\emph{Binding.}
Except on a consistency failure, both records refer to the same
original commitments. At least one signer is honest. If the
accepted digests differ, Eq.~\eqref{eq:p1-check} supplies two
openings of that signer's P1 commitment to distinct digests.
If the digests agree, the two distinct normalized contracts
give a collision in Eq.~\eqref{eq:digest}. The same comparison
with the honest signer's retained P1 opening ties an accepted
digest to the value originally agreed. A union bound gives
the first inequality.

\emph{Privacy.}
For each honest signer, the Pauli
labels on an encoding copy are uniform for either contract,
because adding $c_j$ to fresh uniform masks is a bijection.
Couple the two executions by using identical physical labels
and the corresponding private masks from Eq.~\eqref{eq:imprint}.
Thus, given the two P1 commitments as a hiding challenge,
one can generate the rest of Charlie's view without knowing
which digest they hide. The physical operations and the outcome
commitments use uniform labels. The private P1 openings and
masks never reach Charlie. Whenever the shared checks permit
progress, the honest signers' private checks succeed for either
agreed contract. The remaining checks depend on the shared
inputs, the physical labels, and the measured residuals.
Lemma~\ref{lem:decode} ensures that decoding does not introduce
a further contract-dependent decision. This simulation preserves
Charlie's adaptive choices and observable outcomes for matched
external histories. A distinguisher for the two views therefore
distinguishes the two commitment vectors with the same advantage,
which is bounded by $\varepsilon_{\mathrm p}$.

\emph{Agreement after a valid release.}
Except on a consistency failure, the same shared messages,
including Charlie's opening, enter both evaluations. By P6 an
honest signer already has the original private openings and
the complete working records of the other signer. If all committed
values agree across the two records, Eq.~\eqref{eq:p1-check}
fixes the digest, and Eq.~\eqref{eq:imprint} fixes every mask.
All subsequent calculations and decisions then agree. A passing
record and a failing local record for the same contract therefore
supply conflicting valid openings to a committed value, except
on a consistency failure. The two actual records suffice for this
comparison, giving the final bound.
\end{proof}

Agreement after a valid release concerns the signers' decisions.
Withholding a message can still prevent completion, and honest
signers need not accept simultaneously.

\subsection{Which guarantees depend on entanglement?}
\label{sec:meaning-certificate}

To separate the roles of classical and quantum information,
consider a classical comparison in which the signers retain P1
and privately verify the digest openings before declaring readiness.
Charlie commits to an independent token and releases it under
the same conditions. With the same communication and commitment
assumptions, the checks on the original digest, readiness, and
token support the same three signing bounds. The additional
question for the GHZ protocol concerns the quality of the
physical records from which the signers recover the digest.

In each working trial the three parties use a common basis.
For such inputs a local model can draw a joint outcome for each
possible common basis in advance and return the corresponding
local components, with the Pauli signs relabeled locally.
The working data alone therefore do not establish nonlocality.
With calibrated measurements, these same correlations can witness
entanglement~\cite{Toth2005TwoSettings}. We next analyze the
distinct tests of nonlocality, working errors, and source fidelity.

\section{Resource certification and parameter estimation}
\label{sec:finite}

The Mermin sample tests nonlocality. The disjoint PE sample
estimates working errors and, under a common-state model, bounds
GHZ fidelity. The three inferences have different assumptions
and error probabilities.

\subsection{Finite-sample Mermin certification}

In P3 the source and measurement devices may be uncharacterized.
A trusted classical interface outside the participants' control generates
fresh settings and seals the responses during the isolation interval. A station can choose or withhold its response before
the deadline but cannot change a sealed outcome. All scheduled
trials count, including the assigned values for missing outcomes.
Isolation matters because the stations must fix their outputs before
learning one another's settings. Erven \emph{et al.}
demonstrated a three-photon Mermin violation with spacelike
separation under a fair-sampling assumption~\cite{Erven2014}.

Let $Q_i$ be the product of the three $\pm1$ outputs in trial
$i$, multiplied by $+1$ for $XXX$ and $-1$ for $XYY$, $YXY$,
and $YYX$. Write $\mathcal F_{i-1}$ for the preceding history
and $q_i=\mathbb E[Q_i\mid\mathcal F_{i-1}]$. The observed and
average conditional scores are
\begin{equation}
\widehat M=\frac4{N_M}\sum_{i=1}^{N_M}Q_i,\qquad
\bar M=\frac4{N_M}\sum_{i=1}^{N_M}q_i .
\label{eq:mermin-scores}
\end{equation}
For a fixed source and fixed measurements on independent copies,
$\bar M$ equals the expected score $M_0$. To allow for memory
between trials, we use a one-sided confidence bound
\begin{equation}
\begin{aligned}
M_L&=\widehat M-\delta_N,\qquad
\delta_N=4\sqrt{\frac{2\ln(1/\varepsilon_M)}{N_M}},\\
\Pr[\bar M<M_L]&\le\varepsilon_M .
\end{aligned}
\label{eq:ML}
\end{equation}
Indeed, $Q_i-q_i$ has conditional mean zero and lies in an
interval of length two. The Azuma--Hoeffding inequality gives
$\Pr[\sum_i(Q_i-q_i)\ge N_M u]\le\exp(-N_M u^2/2)$
for $u>0$~\cite{Hoeffding1963,Azuma1967}. Choosing
$u=\delta_N/4$ yields Eq.~\eqref{eq:ML}.

For fresh inputs and isolated stations, the four signed products
in any deterministic local assignment multiply to $-1$, so at
most three can equal $+1$. Randomization and access to the past
therefore still give $q_i\le1/2$ for local strategies. Their
probability of reaching $M_L\ge M_{\min}>2$ is at most
$\varepsilon_M$. For a related treatment of finite Bell tests
with memory, see Ref.~\cite{Elkouss2016}.

The protocol chooses $M_{\min}>2\sqrt2$ because, for a fixed
quantum realization, an expected score above $2\sqrt2$ excludes
biseparability~\cite{Bancal2011DIWitness} and gives a nontrivial
fidelity bound for a GHZ state extractable by local
channels~\cite{Kaniewski2016SelfTesting}. Equation~\eqref{eq:ML}
concerns the tested average. Certification of an individual
retained copy is a distinct task, illustrated experimentally for
four-qubit GHZ states by dos Santos Martins
\emph{et al.}~\cite{Martins2026}. To assess the actual signing
measurements, the parties use the second sample.

\subsection{Estimating errors in the working records}

The PE measurements in P4 use the same Pauli operations and
bases as P5. For each stream $s$, let $\ell(s)$ denote the
corresponding parity, with $\ell(AX)=\ell(BX)=X$,
$\ell(AZ)=AC$, and $\ell(BZ)=BC$. The $AB$ comparison is also
tested in P4. Assign the same statistical error budget
$\varepsilon_s=\varepsilon_*$ to each stream. The upper estimates
in P4 are
\begin{equation}
\begin{aligned}
e_\ell^U&=\min\{1,\widehat e_\ell+\xi\},\\
\xi&=\sqrt{\frac{(m+n)(n+1)}{2mn^2}
                   \ln\frac1{\varepsilon_*}} .
\end{aligned}
\label{eq:serfling-bound}
\end{equation}

P2 allocates $m+2n$ pairs. Fix a stream $s$ encoded by $G$ and
condition on the set of $n$ pairs assigned to the other signer.
The remaining $m+n$ pairs are split uniformly into $m$ PE pairs
and $n$ working pairs for $G$. Each pair contributes one residual
bit for $\ell(s)$.

First consider a fixed list of these bits. Let
$e_s^{\mathrm W}=w(\mathbf e_s)/n$ be the working error fraction.
The population mean minus the test mean is
$n(e_s^{\mathrm W}-\widehat e_{\ell(s)})/(m+n)$.
Serfling's inequality~\cite{Serfling1974Sampling} gives
\[
\Pr[e_s^{\mathrm W}>\widehat e_{\ell(s)}+\xi]
\le \exp\!\left[-\frac{2mn^2\xi^2}{(m+n)(n+1)}\right]
=\varepsilon_*.
\]
We use this margin throughout, although a tighter correction
exists for $m>n$~\cite{Bardenet2015}.

For the quantum sampling step~\cite{Bouman2010}, assume calibrated
operations and truthful reports. The commuting parities
$X_AX_BX_C$, $Z_AZ_C$, and $Z_BZ_C$ admit a joint spectral
distribution across all copies. It defines a virtual list of
residuals whose marginals reproduce the measured parities after
Pauli sign correction. This construction assigns no simultaneous
values to incompatible local observables.

The random assignments are independent of this list. Conditioning
on the pairing and the basis assignments within pairs leaves the
PE split uniform. Any loss handling or replacement must preserve
this property for the argument to apply. Averaging over these choices and the virtual list preserves
the bound for each stream.

If $n\tau_{\ell(s)}\le t_s$, passing PE but failing the raw check
for $s$ implies $e_s^{\mathrm W}>\widehat e_{\ell(s)}+\xi$.
When this threshold condition holds for all four streams, a
union bound gives
\begin{equation}
\Pr[A_{\mathrm{PE}}\land\exists s:\ w(\mathbf e_s)>t_s]
\le \varepsilon_{\mathrm{PE}}=4\varepsilon_* .
\label{eq:pe-raw-joint}
\end{equation}
Sharing the PE sample is valid because the union bound requires
no independence between streams. Equation~\eqref{eq:pe-raw-joint}
bounds a joint event, without conditioning on PE passage.
The signers still check the actual error counts at P8.

\subsection{GHZ fidelity and tripartite entanglement}
\label{sec:calibrated-evidence}

How much GHZ fidelity do the observed parities imply?
Assume independent PE and working copies of a common three-qubit
state $\rho$ before encoding, ideal calibrated operations, and
truthful reports. Distinguish the population error probability
$e_\ell=\Pr_\rho(\Delta_\ell=1)$ from its sample frequency
$\widehat e_\ell$.
For $S_1=X_AX_BX_C$, $S_2=Z_AZ_C$, $S_3=Z_BZ_C$, the rates
$e_X,e_{AC},e_{BC}$ are the respective expectations of
$(I-S_i)/2$.

\begin{proposition}[Fidelity from the working parities]
\label{prop:calibrated-ghz}
The fidelity $F_{\mathrm{GHZ}}(\rho)=
\langle\mathrm{GHZ}|\rho|\mathrm{GHZ}\rangle$ satisfies
\begin{equation}
F_{\mathrm{GHZ}}(\rho)\ge1-e_X-e_{AC}-e_{BC}.
\label{eq:calibrated-ghz-fidelity}
\end{equation}
In particular, a sum of the three error probabilities below
$1/2$ certifies genuine tripartite entanglement.
\end{proposition}

\begin{proof}
The commuting projectors $P_i=(I+S_i)/2$ have a one-dimensional
common range spanned by the GHZ state. Taking the expectation of
$P_1P_2P_3\ge I-\sum_i(I-P_i)$ gives the stabilizer
bound~\cite{Kalev2019}. Across each bipartition the largest squared
Schmidt coefficient of the GHZ state is $1/2$. By convexity the
same fidelity ceiling applies to mixtures of states separable
across different bipartitions~\cite{Acin2001}.
\end{proof}

The two $Z$ comparisons play different roles. For example,
$|\Phi^+\rangle_{AC}|+\rangle_B$, with
$|\Phi^+\rangle=(|00\rangle+|11\rangle)/\sqrt2$, has
$\langle S_1\rangle=\langle S_2\rangle=1$ but
$\langle S_3\rangle=0$. The $BC$ comparison distinguishes this
biseparable state from the target even when the first two
correlations are perfect.

For finite data, a one-sided Hoeffding bound for each of the
three rates and a union bound~\cite{Hoeffding1963} give
\begin{equation}
\begin{aligned}
\delta_W&=\sqrt{\frac{\ln(3/\varepsilon_W)}{2m}},\\
F_L&=\max\{0,1-\widehat e_X-\widehat e_{AC}
                  -\widehat e_{BC}-3\delta_W\}.
\end{aligned}
\label{eq:calibrated-witness-ci}
\end{equation}
Then $\Pr[F_{\mathrm{GHZ}}(\rho)<F_L]\le\varepsilon_W$,
even though the two $Z$ comparisons share outcomes.
If PE allows at most $L$ errors per parity, passage implies
$F_L\ge\max\{0,1-3L/m-3\delta_W\}$. Whenever this floor exceeds
$1/2$,
\begin{equation}
\Pr[A_{\mathrm{PE}}\land F_{\mathrm{GHZ}}(\rho)\le1/2]
\le\varepsilon_W .
\label{eq:pe-witness-joint}
\end{equation}
For correlated noise, Dirkse \emph{et al.} derive confidence
intervals for an expectation averaged across
trials~\cite{Dirkse2020}. Here we use the common-state model
to compare sources at fixed Mermin score and to quantify the
additional information available from $AB$.

\section{Noise tolerance and entanglement advantage}
\label{sec:performance}
\label{sec:implementation}

We first compare the acceptance bounds for three noise models
at fixed Mermin score. We then ask how small the parity error
probabilities can be without genuine tripartite entanglement.

\subsection{Noise tolerance and honest acceptance}
\label{sec:noise-performance}

We consider white noise, phase mixing, and independent amplitude
damping before encoding. Let $\Phi_\pm$ denote the projectors onto
$|\mathrm{GHZ}^{\pm}\rangle=(|000\rangle\pm|111\rangle)/\sqrt{2}$.
The three source states are
\begin{equation}
\begin{aligned}
\rho_v&=v\Phi_++(1-v)I_8/8,\\
\rho_q&=(1-q)\Phi_++q\Phi_-,\\
\rho_\gamma&=\mathcal A_\gamma^{\otimes3}(\Phi_+).
\end{aligned}
\label{eq:source-models}
\end{equation}
Here $I_8$ is the identity on three qubits, $v$ is the visibility,
$q$ is the probability of a relative phase flip, and $\gamma$ is the
damping probability of each qubit. The amplitude-damping channel
$\mathcal A_\gamma$ has Kraus operators
\[
\begin{aligned}
K_0&=|0\rangle\langle0|+\sqrt{1-\gamma}\,|1\rangle\langle1|,\\
K_1&=\sqrt{\gamma}\,|0\rangle\langle1|.
\end{aligned}
\]

Table~\ref{tab:compact-noise} gives the expected Mermin score $M_0$
and the parity error probabilities for each model. Permutation
symmetry gives $e_{AB}=e_{AC}=e_{BC}\equiv e_Z$. With ideal $X$
and $Y$ measurements, $M_0=8\operatorname{Re}\langle000|\rho|111\rangle$.
In all three models, the same coherence determines the $X$ parity,
so that
\begin{equation}
e_X=(4-M_0)/8.
\label{eq:matched-x}
\end{equation}
At the same $M_0$, phase mixing preserves perfect $Z$ agreement,
whereas amplitude damping can produce unequal outcomes. The
subsequent parity checks distinguish these sources.

\begin{table}[!t]
\caption{Expected Mermin scores and parity error probabilities for
noisy GHZ states. The three pairwise $Z$ errors have the same marginal
probability $e_Z$ in each model.}
\label{tab:compact-noise}
\small
\setlength{\tabcolsep}{2.5pt}
\begin{ruledtabular}
\begin{tabular}{lccc}
Noise model & $M_0$ & $e_X$ & $e_Z$\\
\hline
White noise & $4v$ & $(1-v)/2$ & $(1-v)/2$\\
Phase mixture & $4(1-2q)$ & $q$ & $0$\\
Amplitude damping & $4(1-\gamma)^{3/2}$ &
$\frac{1-(1-\gamma)^{3/2}}{2}$ & $\gamma(1-\gamma)$
\end{tabular}
\end{ruledtabular}
\end{table}

A binary BCH subcode $[16383,384,d\ge2001]$ encodes the
384-bit digest~\cite{Bose1960BCH}. A primitive narrow-sense
binary BCH code of length $2^{14}-1$ and designed distance $2001$
has dimension at least $16383-14\times1000=2383$, so it contains
such a subcode. For each of the four streams we set
$n=16383$ and the error cutoff $t_s=t_0=1000$. We use $N_M=7196$ triples for certification,
$m=32768$ pairs for PE, and $N_{\mathrm R}=5000$ reserve triples,
giving a total of
\begin{equation}
N_\Sigma=N_M+2m+4n+N_{\mathrm R}=143264.
\label{eq:fixed-resource-count}
\end{equation}
We assume independent and identically distributed copies, ideal
operations and measurements, loss-free transmission, and successful
classical delivery and activation. Under loss, aborts due to missing
records or reserve exhaustion require separate failure terms.

\begin{figure}[!t]
\centering
\includegraphics[width=\columnwidth]{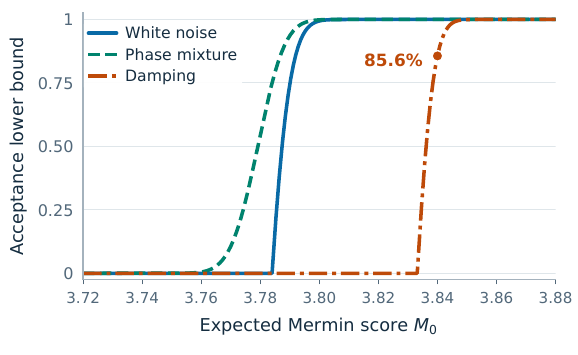}
\caption{Honest acceptance under different noise models. The curves
give lower bounds on the probability of protocol acceptance as a
function of the expected Mermin score $M_0$. All three models use
the same allocation with $m=32768$ PE pairs. The marker indicates the
$85.6\%$ lower bound for amplitude damping at $M_0=3.84$.}
\label{fig:protocol-performance}
\end{figure}

For $M_{\min}=3.2$ and $\varepsilon_M=10^{-10}$, the margin
in Sec.~\ref{sec:finite} is $\delta_N\simeq0.3200$. Each trial
gives $Q_i=+1$ with probability $\pi_M=(4+M_0)/8$. Passing the
Mermin test requires at least
\[
K_{\min}=\left\lceil N_M(4+M_{\min}+\delta_N)/8\right\rceil=6765
\]
positive outcomes. Write $b_{N,p}(k)$ for the probability of more
than $k$ successes in $N$ independent Bernoulli trials with success
probability $p$,
\begin{equation}
b_{N,p}(k)=\sum_{j=k+1}^{N}\binom Nj p^j(1-p)^{N-j}.
\label{eq:binomial-tail}
\end{equation}
The certification probability is
\begin{equation}
P_M(M_0)=b_{N_M,\pi_M}(K_{\min}-1).
\label{eq:mermin-pass}
\end{equation}
At $M_0=3.84$, the probability of failing certification is
$5.79\times10^{-86}$ to three significant figures for all three
sources.

Both $e_X$ and $e_Z$ enter the subsequent tests. For
$\varepsilon_s=\varepsilon_*=2.5\times10^{-11}$ per working stream
and $\tau_\ell=\tau=t_0/n$ for every parity, the sampling margin
$\xi\simeq0.03343072$ of Sec.~\ref{sec:finite} gives a common PE
error count limit
\begin{equation}
L=\left\lfloor m(\tau-\xi)\right\rfloor=904.
\label{eq:pe-count-cutoff}
\end{equation}
PE checks one $X$ parity and three $Z$ parities. The working
records contain two $X$ streams and two $Z$ streams. The sums of
the individual rejection probabilities in the two stages are
therefore
\begin{equation}
\begin{aligned}
B_{\mathrm{PE}}&=b_{m,e_X}(L)+3b_{m,e_Z}(L),\\
B_{\mathrm W}&=2b_{n,e_X}(t_0)+2b_{n,e_Z}(t_0).
\end{aligned}
\label{eq:rejection-sums}
\end{equation}
The three $Z$ checks in PE share the same outcomes. A union bound
allows for their correlations. The probability $P_{\mathrm a}$
that both honest signers accept satisfies
\begin{equation}
P_{\mathrm a}\ge
\max\{0,P_M(M_0)-B_{\mathrm{PE}}-B_{\mathrm W}-\varepsilon_T\}.
\label{eq:compact-acceptance}
\end{equation}
Here $\varepsilon_T$ accounts for classical message inconsistency.
We set $\varepsilon_T=0$ in Fig.~\ref{fig:protocol-performance}.

Figure~\ref{fig:protocol-performance} shows that phase mixing gives
the highest acceptance lower bound because it preserves the $Z$
correlations. Amplitude damping requires a higher Mermin score
to reach a comparable bound in the range shown.

At $M_0=3.84$, all three sources have $e_X=0.02$.
White noise and phase mixing give $e_Z=0.02$ and $0$, respectively,
with rejection probabilities bounded by $2.63\times10^{-20}$ and
$6.57\times10^{-21}$. For amplitude damping, $e_Z\simeq0.02613$
and the acceptance lower bound drops to $85.6\%$.

PE accounts for most of this reduction. Here $e_Z$ is close
to the cutoff $L/m\simeq2.759\%$, and a single $Z$ check fails
with probability $4.79\%$. To combine the three checks, let $N_0$ count
the corrected $Z$ trials with three equal bits and $N_K$ those in
which only party $K$ differs. Each pair $ij\in\{AB,AC,BC\}$
has $N_i+N_j$ errors. By symmetry, each of the two patterns
that cause an error on a given pair has probability $e_Z/2$.
Thus, for the models in Table~\ref{tab:compact-noise},
$(N_0,N_A,N_B,N_C)$ is multinomial with $m$ trials and
probabilities $(1-3e_Z/2,e_Z/2,e_Z/2,e_Z/2)$.

All three $Z$ checks pass when the largest pairwise count
is at most $L$. Since the $X$ test uses independent copies,
\[
\Pr[A_{\mathrm{PE}}]=
[1-b_{m,e_X}(L)]\,
\Pr\!\left[\max_{ij}(N_i+N_j)\le L\right].
\]
For amplitude damping at $M_0=3.84$, summing over the allowed
counts gives $1-\Pr[A_{\mathrm{PE}}]\simeq11.44\%$.
For a common comparison across the three models,
Fig.~\ref{fig:protocol-performance} uses the union bound in
Eq.~\eqref{eq:rejection-sums}, which gives
$B_{\mathrm{PE}}\simeq14.37\%$ at this point.

Doubling the PE sample to $m=65536$ reduces the statistical
margin to $\xi\simeq0.03051806$ and raises the allowed error count
to $L=2000$. For the same amplitude-damping source we obtain
\begin{equation}
1-P_{\mathrm a}\le8.84\times10^{-12}+\varepsilon_T.
\label{eq:damping-adjusted-budget}
\end{equation}
The extra $65536$ triples bring the total to $208800$.
Only the PE sample size changes. The encoding, activation,
and verification rules remain fixed.

\subsection{Entanglement advantage in contract signing}
\label{sec:entanglement-requirements}

Can a source reproduce such low parity error probabilities without
genuine tripartite entanglement? Consider an arbitrary three-qubit
state $\rho$ before encoding, with the ideal calibrated measurements
and truthful reporting of Sec.~\ref{sec:finite}. The four working
streams probe three distinct correlations, $X_AX_BX_C$, $Z_AZ_C$,
and $Z_BZ_C$. Since each stream must pass its own test, we consider
the largest of their error probabilities,
\begin{equation}
R_{\mathrm W}(\rho)=\max\{e_X,e_{AC},e_{BC}\}.
\label{eq:resource-rates}
\end{equation}
The ideal GHZ state has $R_{\mathrm W}=0$. We determine the minimum
of $R_{\mathrm W}$ over fully separable and biseparable states.

For a product state, write $\nu_{iP}=\langle P_i\rangle$ for
$P\in\{X,Z\}$. The Bloch-vector constraint and the Cauchy--Schwarz
inequality imply
\[
\begin{aligned}
&\langle X_AX_BX_C\rangle+\langle Z_AZ_C\rangle\\
&\quad\le |\nu_{AX}\nu_{CX}|+|\nu_{AZ}\nu_{CZ}|\\
&\quad\le\sqrt{\nu_{AX}^2+\nu_{AZ}^2}
          \sqrt{\nu_{CX}^2+\nu_{CZ}^2}\le1.
\end{aligned}
\]
By convexity, every fully separable state satisfies
$e_X+e_{AC}\ge1/2$, hence
\begin{equation}
R_{\mathrm W}(\rho)\ge1/4.
\label{eq:fully-separable-min}
\end{equation}
An equal mixture of $|000\rangle$ and $|{+}{+}{+}\rangle$ attains this
bound with all three rates equal to $1/4$.

Biseparable states allow entanglement within any pair and mixtures
across different bipartitions. Their GHZ fidelity is at most
$1/2$~\cite{Acin2001}. Combining this ceiling with the stabilizer
bound in Sec.~\ref{sec:finite}~\cite{Kalev2019} gives
\[
\tfrac12\ge F_{\mathrm{GHZ}}(\rho)\ge
1-e_X-e_{AC}-e_{BC}\ge1-3R_{\mathrm W}(\rho).
\]
Thus every biseparable state satisfies
\begin{equation}
R_{\mathrm W}(\rho)\ge1/6.
\label{eq:bisep-min}
\end{equation}
To show tightness, let $D=|000\rangle\langle000|$ and let $\Pi_i$
project onto $|+\rangle_i|\Phi^+\rangle_{jk}$, where $j,k$ are
the other two parties and $|\Phi^+\rangle=(|00\rangle+|11\rangle)/\sqrt2$.
The biseparable state
\[
\sigma_1=(D+\Pi_A+\Pi_B)/3
\]
has $e_X=e_{AC}=e_{BC}=1/6$ and $e_{AB}=1/3$.

\begin{figure*}[!t]
\centering
\includegraphics[width=\textwidth]{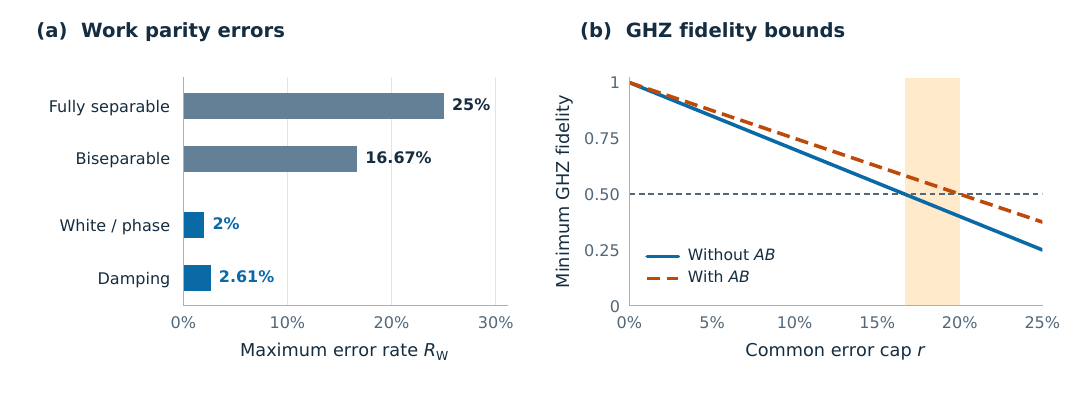}
\caption{Parity errors and tripartite entanglement.
(a) Minimum $R_{\mathrm W}$ for fully separable and biseparable
states (gray) and values for noisy GHZ states at $M_0=3.84$ (blue).
White noise and phase mixing yield the same maximum error probability.
(b) Minimum GHZ fidelity when each retained parity error probability
is at most $r$. The dashed horizontal line marks the biseparable
ceiling of $1/2$. In the shaded interval $1/6\le r<1/5$, including
the $AB$ parity allows genuine tripartite entanglement to be certified.
Both panels assume a common state before encoding, ideal calibrated
measurements, and truthful reporting.}
\label{fig:entanglement-requirements}
\end{figure*}

Figure~\ref{fig:entanglement-requirements}(a) compares these limits
with the sources in Fig.~\ref{fig:protocol-performance}. At $M_0=3.84$,
white noise and phase mixing both give $R_{\mathrm W}=2\%$, while
amplitude damping gives $R_{\mathrm W}\simeq2.61\%$. All three
values lie well below the biseparable limit of $16.67\%$.
White noise and phase mixing share a bar because $e_X$ sets
the maximum for both. Their different $Z$ errors separate the
curves in Fig.~\ref{fig:protocol-performance}.

This separation directly affects the probability of passing the raw
checks. Let $A_{\mathrm W}$ denote passage of all four working
streams on $4n$ independent, loss-free copies of $\rho$, without
conditioning on either earlier test. The observed error fraction
of each stream must not exceed $t_0/n\simeq6.104\%$. For a
biseparable source, at least one stream has an error probability
of at least $1/6$. Its pass probability decreases as the error
probability increases, so
\begin{equation}
\begin{aligned}
\Pr\nolimits_\rho(A_{\mathrm W})
&\le\sum_{j=0}^{1000}\binom{16383}{j}
\left(\frac16\right)^j\left(\frac56\right)^{16383-j}\\
&<1.755\times10^{-363}.
\end{aligned}
\label{eq:bisep-work}
\end{equation}
For the white-noise GHZ state with $v=0.96$, each stream has error
probability $0.02$. A union bound gives
\begin{equation}
\Pr\nolimits_{\rho_v}(A_{\mathrm W}^{c})
\le4b_{16383,0.02}(1000)<3.91\times10^{-201}.
\label{eq:ghz-work}
\end{equation}
At the same block length and cutoff, a noisy GHZ source therefore
produces reliable records in a regime where every biseparable source
has a negligible probability of passing all four checks. This advantage
concerns physical correlations under the prescribed measurements.
The separate Mermin test probes nonlocality.

\subsection{Enhanced entanglement certification}
\label{sec:enhanced-certification}

\begingroup
\interlinepenalty=10000
Each $Z$ test in P4 also yields the $AB$ parity. Although
$Z_AZ_B=(Z_AZ_C)(Z_BZ_C)$, the two individual expectations
need not determine the expectation of their product. The $AB$
parity captures the dependence between the $AC$ and $BC$ errors.
\par\endgroup

Each corrected $Z$ record contains either zero or two disagreeing
pairs. The probability that the three outcomes are not all equal is
therefore
\begin{equation}
q_Z=\frac{e_{AB}+e_{AC}+e_{BC}}{2}.
\label{eq:z-disagreement}
\end{equation}
Let $P_Z$ project onto the subspace spanned by $|000\rangle$ and
$|111\rangle$, and let $P_X=(I+X_AX_BX_C)/2$. These projectors
commute and satisfy $P_XP_Z=\Phi_+$. Using
$P_XP_Z\ge P_X+P_Z-I$, we obtain the two-setting stabilizer
bound~\cite{Toth2005TwoSettings,Toth2005Formalism}
\begin{equation}
\begin{aligned}
F_{\mathrm{GHZ}}(\rho)&=\operatorname{Tr}(\rho P_XP_Z)\\
&\ge1-e_X-q_Z\\
&=1-e_X-\frac{e_{AB}+e_{AC}+e_{BC}}2.
\end{aligned}
\label{eq:full-z-witness}
\end{equation}
Before truncation at zero, the gain over the three-parity bound is
\begin{equation}
\begin{aligned}
e_{AC}+e_{BC}-q_Z&=\frac{e_{AC}+e_{BC}-e_{AB}}2\\
&=\Pr[\Delta_{AC}=\Delta_{BC}=1].
\end{aligned}
\label{eq:parity-gain}
\end{equation}
Thus the extra parity removes the double counting of simultaneous
$AC$ and $BC$ errors.

Suppose now that each retained population error probability is at
most $r$. Define
$R_{\mathrm{PE}}(\rho)=\max\{R_{\mathrm W}(\rho),e_{AB}\}$.
For $J\in\{\mathrm W,\mathrm{PE}\}$, let $F_{\min}^J(r)$ denote the
minimum GHZ fidelity among all three-qubit states with $R_J(\rho)\le r$.
The bounds above give the following tight minima for $0\le r\le1$,
\begin{equation}
\begin{aligned}
F_{\min}^{\mathrm W}(r)&=\max\{0,1-3r\},\\
F_{\min}^{\mathrm{PE}}(r)&=\max\{0,1-5r/2\}.
\end{aligned}
\label{eq:tight-fidelity}
\end{equation}

To establish tightness, label each joint eigenstate of
$X_AX_BX_C$, $Z_AZ_C$, and $Z_BZ_C$ by three bits. A bit is zero
for eigenvalue $+1$ and one for $-1$. The target GHZ state has
label $000$, and the $AB$ error bit is the sum modulo two of the
last two bits.

For $0\le r\le1/3$, assign probability $r$ to each of the labels
$100$, $010$, and $001$. The remaining weight on $000$ gives
fidelity $1-3r$, and all three working error probabilities equal $r$.
For $0\le r\le2/5$, assign probability $r$ to $100$ and $r/2$
to each of $010$, $001$, and $011$. All four error probabilities
then equal $r$, and the remaining weight on $000$ gives fidelity
$1-5r/2$. At the respective endpoints both constructions reach
zero fidelity and remain feasible for larger $r$.

Figure~\ref{fig:entanglement-requirements}(b) shows how the additional
parity extends the range over which the common cap certifies genuine
tripartite entanglement. The three-parity bound exceeds $1/2$ for
$r<1/6$, while the four-parity bound does so for $r<1/5$. The latter
threshold is attained by the biseparable state
\[
\sigma_2=(2D+\Pi_A+\Pi_B+\Pi_C)/5,
\]
whose four error probabilities all equal $1/5$. Thus the minimum
of the largest error probability over biseparable states rises from
$1/6$ to $1/5$ when $AB$ is included. At $r=0.18$, for example,
the fidelity lower bound rises from $0.46$ to $0.55$. The shaded
interval $1/6\le r<1/5$ quantifies the gain in certification at
fixed measurement settings. The signing thresholds remain unchanged.

\begingroup
\interlinepenalty=10000
\textit{Finite samples.}
For the measured PE frequencies, let
$\widehat q_Z=(\widehat e_{AB}+\widehat e_{AC}+\widehat e_{BC})/2$.
Each corrected $Z$ record contributes a single binary variable that
equals one when the three outcomes are not all equal. Together with
the $m$ separate $X$-parity observations, these give $2m$ independent
Bernoulli variables in the assumed source model. Their sum
$m(\widehat e_X+\widehat q_Z)$ falls below its expectation by
$m\delta$ or more with probability at most $e^{-m\delta^2}$ for
$\delta>0$ by Hoeffding's inequality~\cite{Hoeffding1963}. Hence,
with probability at least $1-\varepsilon_W$,
\begin{equation}
F_{\mathrm{GHZ}}(\rho)\ge1-\widehat e_X-\widehat q_Z
-\sqrt{\frac{\ln(1/\varepsilon_W)}{m}}.
\label{eq:full-z-finite}
\end{equation}
\par\endgroup
\noindent On PE passage, each observed error frequency is at most $L/m$.
The right-hand side is then at least
\begin{equation}
f=1-\frac{5L}{2m}-\sqrt{\frac{\ln(1/\varepsilon_W)}{m}}.
\label{eq:full-z-floor}
\end{equation}
For $\varepsilon_W=10^{-10}$, the two allocations
$(m,L)=(32768,904)$ and $(65536,2000)$ give $f=0.90452$ and
$0.90496$, respectively, rounded down. For either allocation,
the probability of passing PE while the actual fidelity lies below
$f$ obeys the joint bound
\begin{equation}
\Pr[A_{\mathrm{PE}}\land F_{\mathrm{GHZ}}(\rho)<f]
\le\varepsilon_W.
\label{eq:full-z-joint}
\end{equation}
The budget applies to one prespecified report, either
Eq.~\eqref{eq:calibrated-witness-ci} or Eq.~\eqref{eq:full-z-finite}.

The records thus quantify the reliability of the encoded contract
and constrain the entanglement of the underlying state. Retaining
the $AB$ parity strengthens the latter guarantee without additional
qubits, new measurement settings, or changes to the acceptance procedure.

\section{Conclusion}
\label{sec:conclusion}

We have developed a three-party quantum contract-signing protocol
based on GHZ states that combines conditional activation with
independent verification by the two signers. Encoding the contract
digest in multipartite correlations allows all quantum operations
and measurements to be completed before activation. Subsequent
activation and verification require only classical communication
and computation, eliminating the need for quantum storage throughout
the waiting period.

Under the stated assumptions and with at most one dishonest
participant, the protocol provides contract binding, privacy from
the activating party, and agreement after a valid release.
Parity checks and classical error correction allow the signers to
recover the agreed digest from noisy records. Our finite-sample analysis shows
that sources with identical Mermin scores can yield substantially
different acceptance bounds, highlighting the importance of
characterizing the correlations directly involved in signing.

The three working parities correspond to $X_AX_BX_C$,
$Z_AZ_C$, and $Z_BZ_C$. With ideal calibrated measurements and truthful
reporting, the largest of their error probabilities is at least
$1/6$ for every biseparable three-qubit state. A GHZ state mixed
with $4\%$ white noise gives only $2\%$ for each parity. Including
$Z_AZ_B$ in the maximum raises the tight biseparable lower bound
from $1/6$ to $1/5$. This fourth parity uses the same $Z$ test outcomes and requires
no additional measurements or changes to the signing thresholds.

These results establish a direct connection between multipartite
entanglement and the reliability of quantum contract records.
An important open question is whether comparable guarantees can
be established under weaker assumptions on the signing devices.
Extending the protocol to correlated noise and transmission losses,
together with experimental demonstrations of its resource
requirements, would further clarify the practical potential of
quantum contract signing.

\section*{}
This work is supported by the National Natural Science Foundation of China (Grant No. 12475020), Quantum Science and Technology-National Science and Technology Major Project (Grant No. 2021ZD0301701), and the National Key Research and development Program of China (Grant No. 2023YFC2205802).

\end{document}